\documentclass{article}
\usepackage{graphicx} 
\usepackage[margin=3cm]{geometry} 
\usepackage{amssymb} 
\usepackage{amsthm}
\usepackage{amsmath}
\usepackage{mathtools}
\usepackage{xcolor}
\usepackage{bm}
\usepackage{pifont}
\usepackage{colortbl}
\usepackage{multirow}
\usepackage[normalem]{ulem}
\usepackage{comment}
\usepackage{booktabs}
\usepackage[backend=biber,style=numeric,citestyle=numeric,sorting=none]{biblatex}
\usepackage{authblk}

\title{BAD is Good: Barycentre Augmented Distances are informative high body order features}
\author[1]{Zs\'ofia Kereszt\'ely\thanks{These authors contributed equally}}
\author[2]{Zichen Sun\protect\footnotemark[1]}
\author[3]{Ilyes Batatia}
\author[4]{Ferenc Husz\'ar}
\author[5]{Christoph Ortner}
\author[6,7]{G\'abor Cs\'anyi}
\affil[1]{Massachusetts Institute of Technology, 77 Massachusetts Avenue, Cambridge, MA, USA}
\affil[2]{Peking University, Beijing, China}
\affil[3]{Engineering Laboratory, University of Cambridge, Trumpington St. Cambridge CB2 1PZ, UK}
\affil[4]{Computer Laboratory, University of Cambridge, 15 JJ Thomson Ave. Cambridge, CB3 0FD, UK}
\affil[5]{Department of Mathematics, University of British Columbia, Vancouver, V6T 1Z2, BC, Canada}
\affil[6]{Yusuf Hamied Department of Chemistry, University of Cambridge, Lensfield Rd. Cambridge CB2 1EW, UK}
\affil[7]{Max Planck Institute for Polymer Research, Ackermannweg 10, Mainz, 55128, Germany}

\date{\today}

\def\rr{{\bm r}}
\def\R{\mathbb{R}}

\begin{document}

\maketitle

\begin{abstract}
    It was shown recently that reconstruction of a point set in 3D up to isometries is not possible from just the knowledge of the multiset of triangles which have the points as vertices, i.e. the three-point-correlation. It has also been shown that features generated by a generalised Weisfeiler-Leman algorithm (akin to ``message passing'') using four-point-correlation are sufficient. Here we discuss the observation that  computing all mutual distances between the points and also their barycenter provides a very rich set of features that are very simple and cheap to compute and contain N-point correlations. We show that further such invariants are easy to construct by (i) introducing a radial basis, and (ii) considering higher order moments of the point cloud density. 
\end{abstract}

\section{Introduction}

We wish to construct features of a finite set of 3-vectors that are invariant to rotation and permutation, and allow the distinction of all inequivalent point sets.  We demand that the features are analytic functions of the original 3-vectors, and this rules out any construction based on sorting. This turns out to be hard, see \cite{counterexample} and \cite{Pozdnyakov2022incompleteness} for examples of point sets that are degenerate with respect to the set of mutual distances and also the set of all triangles that can be formed by choosing the vertices from the point set.

\section{Theory}

In this section we review the construction of features of a point cloud that are invariant under isometries and permutations. We then introduce the barycenter augmented features and discuss various generalizations. 

\subsection{Invariant features of a point cloud}
Let $R := \{\rr_j\}_{j = 1}^{|R|} \subset \R^d$, normally $d = 3$, be a point cloud (multi-set, unordered but allowing repeated elements); we think of these as relative vectors to an origin.
Two point clouds that are identical up to relabelling (permutations) and an isometry are considered equivalent. It is therefore interesting to construct features of point clouds $R$ that are invariant under these symmetries but uniquely identify the equivalence class. 

A standard approach to obtaining rotational invariance is to consider the vectors' mutual scalar products, given by the Gram matrix
\begin{equation}
    G_{ij} = \rr_i \cdot \rr_j.
\end{equation}
The matrix $G$ is invariant to rotations, and knowledge of $G$ allows the reconstruction of the point cloud $R$ - however, $G$ is not permutation invariant: permuting the index labels of the point set permutes rows and columns of $G$. 
A possible solution is to work with the multiset of the elements of $G$, 
\begin{equation}
    \label{eqn:H0_definition}
    H_0 := H_{\rm gram} := \big\{ \rr_i \cdot \rr_j \,: \, 1 \leq i,j  \leq |R| \big\}.
\end{equation}
that is, to drop the labels of the mutual scalar products. 
This multiset $H^0$ is invariant under both isometries and permutations, however the structure pairs in \cite{counterexample}, although not related by symmetry, have the same $H^0$ histogram, i.e. $H^0$ does not distinguish some inequivalent structures. Furthermore, the map $R \rightarrow H^0$ even ceases to be locally invertible at the locations where the aforementioned structure pairs become identical, see \cite{Pozdnyakov2021invertibility}. 


The currently accepted approach is to add higher order information to the feature set: the histogram of triangles, tetrahedra, etc \cite{Willatt2019,ACE}. This is systematic, and provides a rich feature set, which can be efficiently computed, however its size grows as $|R|^N$ where $N$ is the order.



\subsection{Barycenter augmented distance features}
There has been recent work showing that multiple iterations of the higher order Weisfeiler-Leman algorithm on a point cloud yields features that can distinguish all structures that are not related by symmetry \cite{DelleRose2023WL}. A key step in the construction is the \emph{Barycenter Lemma}, which states that knowledge of the multiset of distances from a given point $i$ to every other point, together with the unordered collection of the equivalent multisets for every other point, determines the distance of point $i$ to the barycenter of the point set. This motivates exploring an expanded feature set that includes the knowledge of the barycenter itself. 

\begin{figure}
    \centering
    \includegraphics[width=0.9\linewidth]{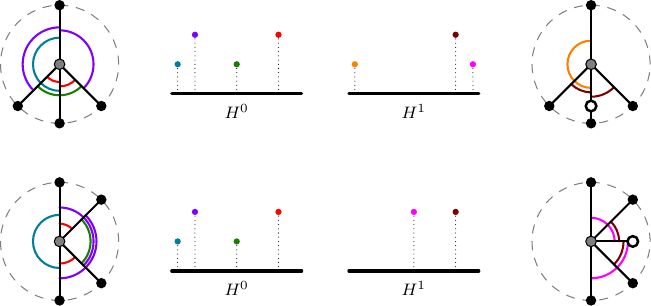}
    \caption{Illustration of the barycentre-augmented distance features. The rows show two configurations of four atoms (black) around one central atom (grey). Coloured arcs annotate pairwise angles between the atoms. The second column shows the histogram of inner products $H^0$ as defined in Eqn.\ \eqref{eqn:H0_definition}. The two configurations are indistinguishable based on $H^0$, thus demonstrating the incompleteness of the histogram of distances representation. The right panels show the atomic configurations augmented by their scaled barycentres (white circle). $H^1$ is the multiset of inner products taken between atom locations and the barycentre as defined in Eqn.\ \eqref{eqn:H1_definition}. The two configurations result in different $H^1$, demonstrating how barycenter-augmentation can resolve the degeneracies of the representation.}
    \label{fig:barycenter_explanatory}
\end{figure}

Let the barycentre of a point cloud $R$ be given by
\begin{equation}
    \bar{R} := |R|^{-1} \sum_{j=1}^{|R|} \rr_j
\end{equation}
Then we construct another histogram of scalar products between $\bar{R}$ and $\rr_j$, 
\begin{equation}
    H_1 := H_{\rm bary} := \big\{ \bar{R} \cdot \rr_j : 1 \leq j \leq |R| \big\},\label{eqn:H1_definition}
\end{equation}
and note that $H_{\rm bary}$ is the multiset of row-means of $G$, information that is not in $H_{\rm gram}$. Let the combined histogram $H$ be the ordered tuple
\begin{equation}
    H = (H_{\rm gram},H_{\rm bary}).
\end{equation}
Then $H$ is invariant under permutations and isometries applied to the original point cloud $R$. 
The observation, from which we are starting and our interest in this object is that $H$ separates the degenerate structure pairs published in~\cite{counterexample}. The surprise is the simplicity of this construction. Figure~\ref{fig:barycenter_explanatory} details this result. 

\subsection{Correlation order of barycenter augmented distance features}
We briefly explain how to convert the histogram construction to a smooth feature map, which enables us to discuss their correlation order and also prepares for the implementation in the MACE framework discussed in the next section. First, we define intermediate tensorial features of order $n$ (which also occur as intermediates in moment tensor potentials~\cite{Shapeev2016MTP})
\begin{equation}
    A_n := \sum_{j=1}^{|R|} \rr_j^{\otimes n} 
    := 
    \sum_{j=1}^{|R|} \underset{n \text{ times}}{\underbrace{\rr_j \otimes \cdots \otimes \rr_j}}. 
\end{equation}  
For example, with this notation, $\bar{R} = A_1 / |R|$. 

Secondly, we observe that the information in the multiset $H^1$ is equivalent to the information stored in the (infinite) {\em ordered} list of power sum polynomial features, 
\begin{equation}
    \bar{F}_{1,n} := \sum_{j=1}^{|R|} \big( \bar{R} \cdot \rr_j \big)^n. 
\end{equation}
More precisely, knowledge of the values $(\bar{F}_{1,n})_{n = 0, 1, 2, \dots}$ allows us to reconstruct the multiset $H^1$ through a sequence of algebraic operations. (This is an elementary invariant theory result; see e.g. \cite{Lang2002Algebra})
The features $\bar{F}_{1,n}$ are smooth, permutation and isometry invariant functions of $R$.

The fact that the features $\bar{F}_{1,n}$ can separate the degenerate pairs must mean that they contain high correlation order information. Indeed, we can see this with some elementary algebra. First, we slightly change the definition (this is not necessary but makes the algebra and notation more convenient); 
\begin{equation}
    F_{1,n} := \sum_{j} \big( A_1 \cdot \rr_j \big)^n, 
\end{equation}
that is, $F_{1,n} = |R|^n \bar{F}_{1,n}$. Since $F_0 = |R|$ we can convert back and forth. 
Now we can simply rewrite this as 
\begin{equation}
    F_{1,n} = \sum_j A_1^{\otimes n} :: \rr_j^{\otimes n}
        = A_1^{\otimes n} :: \sum_j \rr_j^{\otimes n} 
        = A_1^{\otimes n} :: A_n, 
\end{equation} 
where we use the $::$ operator to mean contraction of two tensors of the same shape over all of their indices. 
The key step is when $A_1$ moves outside of the sum, leading to an expression for $F_{1,n}$ that depends directly on the $n$-correlation $A_1^{\otimes n}$. This suggests that any factorization of $F_{1,n}$ must contain terms with correlation order $n$. Of course this does not imply any statement about completeness of the expanded feature set.

Finally, we briefly look at the computational cost. Let us take features $\bar{F}_{1,n}$ up to $n \leq N$ and let us assume an upper bound $|R| \leq J$ on the number of particles in the point cloud. Then, the cost of evaluating $A_1$ and $H_1$ are $O(J)$ while $(F_{1,n})_{n=0}^N$ can be evaluated with $O(NJ)$ cost, i.e., linear in the number of features and linear in the number of particles.  (The naive cost of evaluating $H^0$ is $O(J^2)$ but this is replaced with a linear $O(J)$ scaling implementation in the ACE, MTP and MACE models.)

%
%



\subsection{Extensions}

In the following paragraphs, we discuss a few immediate extensions of the 
barycenter augmented features that are theoretically interesting or 
of practical importance in the implementation that we present in the next 
section. 

\subsubsection{Higher-order moments}
The second-order (quadrupole) moment of a structure $R$ is given by $|R|^{-1} A_2$, from which 
we can construct a histogram $H_2 = \{ \rr_j^T A_2 \rr_j \}_{j = 1}^{|R|}$ and associated permutation invariant power sum features 
\begin{equation}
    F_{2,n} = \sum_{j=1}^{|R|} 
        \big(\rr_j^T A_2 \rr_j \big)^n 
        = A_2^{\otimes n} :: A_{2n}. 
\end{equation}
Analogously, higher order moments result in 
\begin{align}
    H_m &= \big\{ A_m :: \rr_j^{\otimes m} \big\}_{j=1}^{|R|}, \qquad \text{and} \\ 
    F_{mn} &= \sum_{j=1}^{|R|} \big( A_m :: \rr_j^{\otimes m} \big)^n 
        = A_m^{\otimes n} :: A_{mn}.
\end{align}
Once the moments $A_m$ are generated, they can be contracted with an arbitrary combination of lower order $A$-s to yield a scalar. This is precisely the principle behind the moment tensor potential model~\cite{Shapeev2016MTP}, but it is typically truncated at low order, e.g. $n=4$. The interesting aspect of our construction is that it generates high body-order features with very low computational cost.


%

\subsubsection{Local moments}
In the design of machine learning potentials (MLIPs) and other atomistic models, locality of features is a key architectural design choice. Here, instead of a structure $R$ one normally considers an atomic environment $R_i = \{ \rr_{ij} \}_{j \in N(i)}$ where $\rr_{ij} = \rr_i - \rr_j$ with $\rr_j$ actual atomic positions and $j \in N(i)$ if and only if $|\rr_{ij}| < r_{\rm cut}$, which is some specified cutoff radius. 

In this setting, the barycenter construction can be adapted to create new features of the local environment  by introducing a ``smooth local barycenter'' via a cutoff function. We define 
\begin{equation}
    \rr_{ij}^{\text{loc}} = \rr_{ij} f_{\text{cut}}(|\rr_{ij}|)
\end{equation}
where $f_{\rm cut}$ is at least continuously differentiable and $f_{\rm cut}(r) = 0$ for $r \geq r_{\rm cut}$. Then we obtain the local barycenter and resulting power sum features, 
\begin{equation}
    \bar{R}_i = \sum_{j \in N(i)} r_{ij}^{\text{loc}}
    \quad \text{and} \quad 
    F_{i,n} = \sum_{j\in N(i)} (\rr_{ij}^{\text{loc}} \cdot \bar{R}_i)^{n}. 
\end{equation}

In practical models, the construction can be generalised and multiple barycenter-like features can be created that also allow nonlinear encoding of chemical elements, analogously to how element embedding is routinely done to construct local environment features\cite{Tr-ace}. The center atom $i$ and its neighbours $j$ can have different embeddings (labelled below as $e^\mathrm{src}$ and $e^\mathrm{trg}$ , respectively), and each pair of nonlinear equivariant functions $\eta$ and $\xi$ would lead to a different set of higher body moments, 
\begin{align}
e_{i}^{\text{src}} &= \sum_z W^{\text{src}}_{z} \delta_{zz_{i}}, \quad e_{j}^{\text{trg}} = \sum_z W^{\text{trg}}_{z} \delta_{zz_{j}} \\
    A_{i,n}^{\eta} &:= \sum_j \eta(\rr_{ij}^{\text{loc}}, e_{i}^{\text{src}}, e_{j}^{\text{trg}})^{\otimes n} \\ 
    H^{\eta,\xi}_{i,m} &:= \big[ A_{i,m}^\eta :: \xi(\rr_{ij}^{\text{loc}}, e_{i}^{\text{src}}, e_{j}^{\text{trg}})^{\otimes m} \big]_j \\ 
    F_{i,mn}^{\eta,\xi} &:= (A_{i,m}^\eta)^{\otimes n} :: (A_{i,mn}^\xi) 
\end{align}

\section{Implementation in the MACE Framework}

To incorporate  barycenter augmented distance information in MACE, we augment the initial MACE node embedding by adding the precomputed barycentric descriptor, written as $h^{\text{bary}}_{i,k}$, directly to the elemental embedding $h_i$. The initial scalar features (corresponding to the $l=m=0$ subscripts) are therefore updated as
\begin{equation}
    h_{i,00k}\leftarrow  h_{i,00k} +    h_{i,k} ^{\text{bary}}
\end{equation}
After this augmentation, the model proceeds identically to standard MACE: the enriched embedding is lifted into steerable equivariant features through the usual radial--angular projection, Clebsch--Gordan coupling, self tensor product, and subsequent message-passing layers.

For a central atom $i$ and its neighbor atom $j$, we first compute the localised neighbor vectors, into which we fold the radial embedding  :
\begin{equation}
    \rr_{ij,k}^{\mathrm{loc}} 
    = \rr_{ij} \,f_{\mathrm{cut}}(|\rr_{ij}|)\, \mathrm{MLP}_k([j_n(|\rr_{ij}|)]_n, e_i, e_j),
\end{equation}
where $f_{\mathrm{cut}}$ is a smooth polynomial cutoff ensuring locality, $j_n$ are the Bessel functions, and the MLP has $n$ inputs and $k$ outputs. 
Then we compute several barycenters,
\begin{equation}
    \bar R_{i,k} = \frac{1}{\bar{N}} \sum_{j \in \mathcal{N}(i)} \rr_{ij,k}^{\mathrm{loc}},
\end{equation}
where $\bar{N}$ is a constant that denotes the average  number of neighbors within the cutoff radius. Next, we compute the dot product between barycenters and localised neighbour vectors:
\begin{equation}
    f_{ij,k} = \rr_{ij,k}^{\mathrm{loc}} \cdot \bar R_{i,k} .
\end{equation}
An MLP is then applied as a non-linear transformation to introduce higher-order correlations before summing over neighbours, and a LayerNorm is used to keep the feature magnitude consistent with the original node features:
\begin{equation}
    h_{i,k}^{\mathrm{bary}} = \frac{1}{\bar{N}}\sum_{j \in N(i)} \mathrm{MLP}_{k} ([f_{ij,\tilde{k}} + \mathrm{LayerNorm}(f_{ij,\tilde{k}})]_{\tilde{k}})
\end{equation}
Here LayerNorm is defined as:
\begin{equation}x \rightarrow \frac{x-\operatorname{E}[x]}{\sqrt{\operatorname{Var}[x]+\epsilon}}*\gamma+\beta\end{equation}
The mean and standard-deviation are calculated over the feature dimension,  $\gamma$ and $\beta$ are learnable parameters and $\epsilon$ is a small constant.


\section{Results}

\subsection{Effect of barycenter features}
In Figure~2, we compare the accuracy of MACE, MACE with barycenter features (denoted as MACE+Bary), SOAP-GAP, and linear ACE models on the 3BPA benchmark across different correlation orders and max ell.
The performance is evaluated in terms of the root mean square error (RMSE) for both energy and force at 300~K, 600~K, and 1200~K. Overall, the results demonstrate that the correlation order has a more pronounced impact on model accuracy than the highest angular momentum channel  (max\_ell) and introducing barycenter features consistently improves performance across all tested configurations.

In particular, the one-layer MACE+Bary model with correlation order 1 
already outperforms SOAP-GAP and achieves accuracy comparable to that of the standard one-layer MACE with correlation order 2.
Furthermore, the MACE+Bary model with correlation order 2
reaches an accuracy similar to linear ACE with correlation order 4 on the 1200~K test set.
This suggests that the barycenter features successfully capture 
additional effective many-body interactions that are otherwise absent in standard low order MACE. For the correlation order 3 case, 
the improvement of MACE+Bary over the standard MACE is less significant,
likely because the baseline MACE model with correlation order 3 
already incorporates sufficient higher-order geometric correlations.
\begin{figure}[htbp]
  \centering
  \includegraphics[height=8cm]{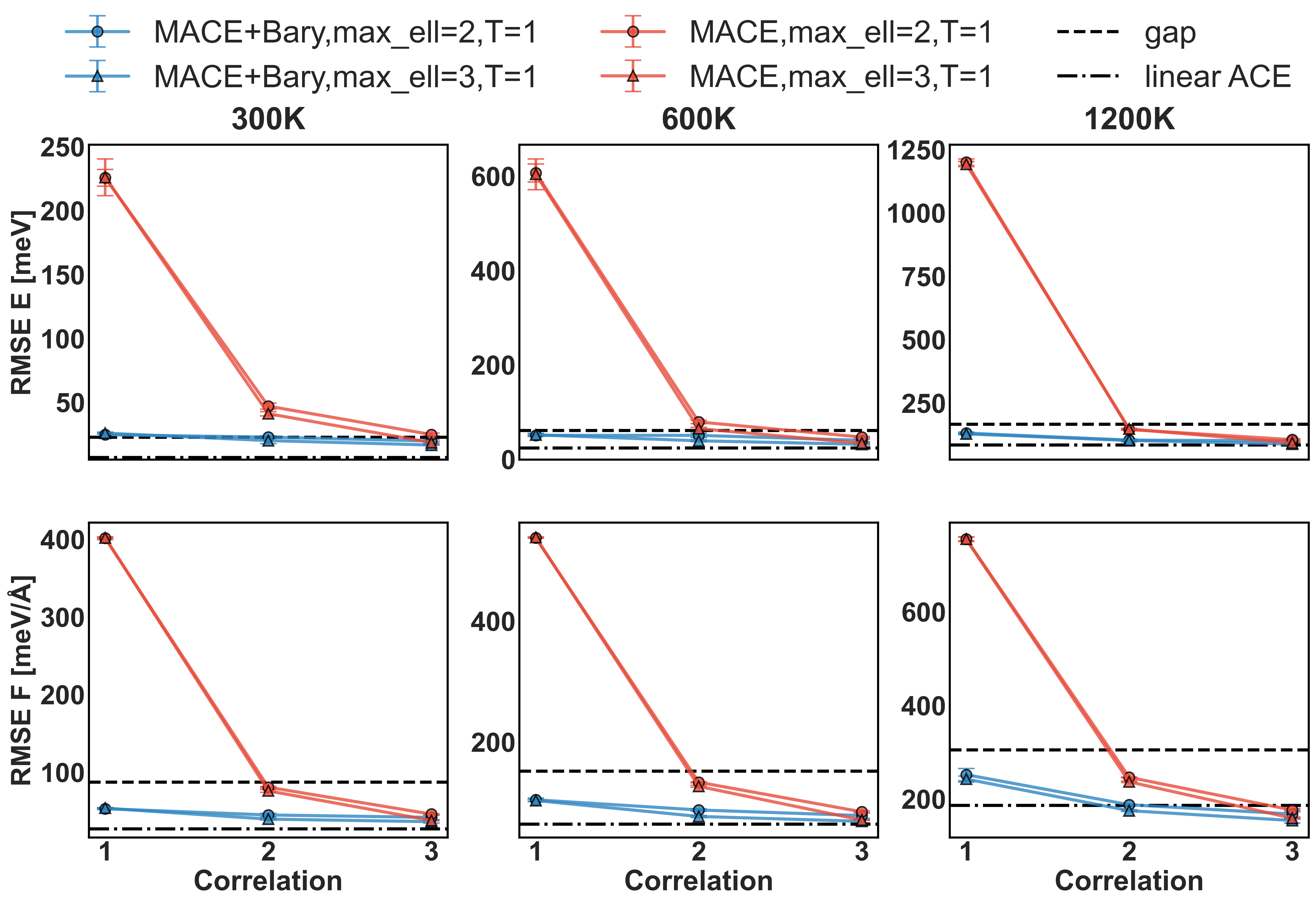}  
  \includegraphics[height=8cm]{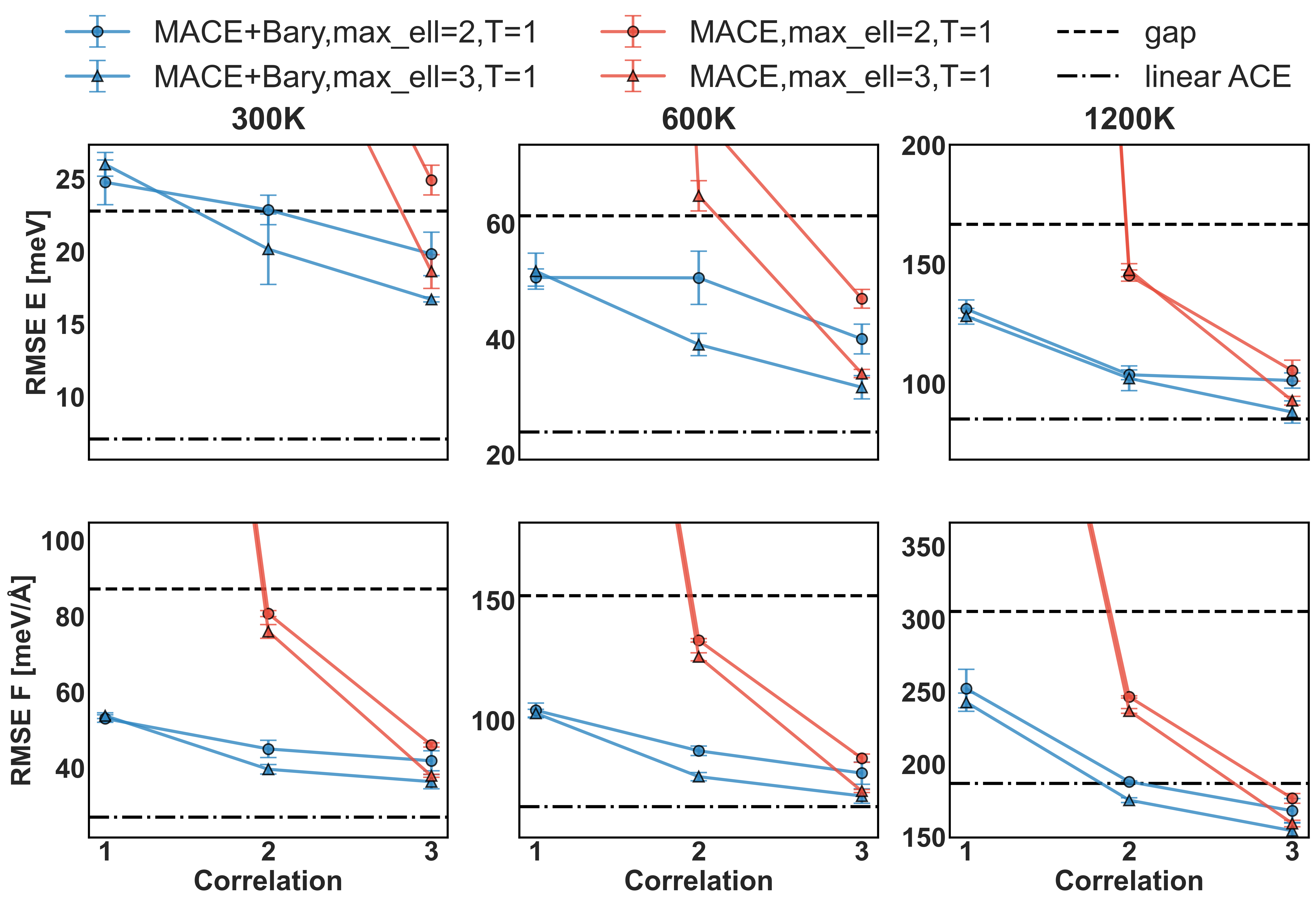} 
  \caption{Performance comparison between a standard MACE model and MACE with barycenter features  on 3BPA dataset of Ref.~\cite{linear-ACE}. Both MACE models are single layer ($T=1$), and the highest angular momentum is indicated by the max\_ell parameter. The horizontal axis is the correlation order of the MACE layer. The bottom panel is the zoomed-in view of the top panel. The graphs include the baselines corresponding to the SOAP-GAP and linear ACE models from Ref.~\cite{linear-ACE}.}
  \label{fig:molecule}
\end{figure}

\subsection{Distinguishing task}

\newcommand{\cmark}{\textcolor{green!60!black}{\ding{52}}}  
\newcommand{\xmark}{\textcolor{red}{\ding{56}}}  

\begin{table}[h!]
\centering
\begin{tabular}{lccc}
\toprule
 & \textbf{2-body} & \textbf{3-body} & \textbf{4-body-nonchiral} \\
\midrule
MACE$_{\nu=1}$ & \xmark  & \xmark  & \xmark \\
MACE$_{\nu=2}$ & \cmark & \xmark & \xmark \\
MACE$_{\nu=3}$ &  \cmark &  \cmark & \xmark \\
MACE$_{\nu=4}$ & \cmark & \cmark & \cmark \\
\midrule
MACE+bary$_{\nu=1}$ & \cmark  & \cmark& \cmark \\
MACE+bary$_{\nu=2}$ & \cmark & \cmark & \cmark \\
MACE+bary$_{\nu=3}$ & \cmark & \cmark & \cmark \\
MACE+bary$_{\nu=4}$ & \cmark & \cmark & \cmark \\
\bottomrule
\end{tabular}
\caption{Distinguishing power of MACE and MACE+bary models on the body-order counter examples of Ref.~\cite{counterexample}.}
\label{tab:dist}
\end{table}

In Table~\ref{tab:dist}, the green ticks indicate cases where the model successfully distinguishes the corresponding body-order counterexamples. The counterexamples are taken from Ref.~\cite{counterexample}. The distinguishing task follows the setup in Ref.~\cite{joshi2023expressive}. As expected, for a one-layer MACE model, MACE with correlation order $\nu = n$ is able to distinguish $n$-body counter examples. In contrast, the MACE+bary model correctly distinguishes all body-order counter examples even at the two-body level (correlation order $\nu = 1$). This result demonstrates that the barycentric features indeed encode higher-body information beyond the nominal body-order of the model. Including barycenter features is thus a promising route towards making smaller and faster models while retaining expressivity, which is expected to be particularly useful when distilling large foundation models for purpose-specific production models.

\printbibliography

\section{Appendix}
Here we list the hyperparameters and trainable parameters of each model. The parameters of the SOAP-GAP and Linear-ACE models are taken from Ref.~\cite{linear-ACE}.
\begin{table}[h]
\centering
\resizebox{\textwidth}{!}{
\begin{tabular}{lccccccccc}
\hline
 & parameter count & max\_ell & correlation & radial channels & layers & cutoff & radial basis&  bary radial basis&   bary radial channels\\
\hline
\multirow{6}{*}{MACE}
 & 110944 & 2 & 1 & \multirow{6}{*}{96} & \multirow{6}{*}{1} & \multirow{6}{*}{6 Å} & \multirow{6}{*}{Bessel Function} & \multirow{6}{*}{--} & \multirow{6}{*}{--} \\
 & 126304 & 3 & 1 &  &  &  &  &  &  \\
 & 112096 & 2 & 2 &  &  &  &  &  &  \\
 & 127840 & 3 & 2 &  &  &  &  &  &  \\
 & 116320 & 2 & 3 &  &  &  &  &  &  \\
 & 136672 & 3 & 3 &  &  &  &  &  &  \\
\hline
\multirow{6}{*}{MACE+bary}
 & 96064  & 2 & 1 & \multirow{6}{*}{64} & \multirow{6}{*}{1} & \multirow{6}{*}{6 Å} & \multirow{6}{*}{Bessel Function} & \multirow{6}{*}{Bessel Function} & \multirow{6}{*}{64} \\
 & 104256 & 3 & 1 &  &  &  &  &  &  \\
 & 96832  & 2 & 2 &  &  &  &  &  &  \\
 & 105280 & 3 & 2 &  &  &  &  &  &  \\
 & 99648  & 2 & 3 &  &  &  &  &  &  \\
 & 111168 & 3 & 3 &  &  &  &  &  &  \\
\hline
\end{tabular}
}
\end{table}

\begin{table}[h]
\centering
\begin{tabular}{lcccc}
\toprule
 & parameters & max\_ell & correlation & cutoff \\
\midrule
SOAP-GAP   & 1500  & 12 & 2 & 6 Å \\
LinearACE  & 35594 & 3  & 4 & 6 Å \\
\bottomrule
\end{tabular}
\end{table}

\end{document}